 \documentclass[final,3p,times]{elsarticle}

\usepackage{amssymb}
\usepackage{amsmath}

\usepackage{graphicx}
\usepackage[caption=false]{subfig}
\usepackage{enumerate}
\usepackage{hyperref}

\newcommand{\lam}{\lambda}
\newcommand{\rwc}{relative wealth condensation}

\newcommand{\awc}{absolute wealth condensation}

\newcommand{\var}{\mbox{Var}}
\newcommand{\sts}{\theta}

\journal{Physica A}

\begin{document}

\begin{frontmatter}



\title{Wealth condensation and poverty dynamics in an agent-based \\asset exchange model with economic growth}


\author[indp]{Amy Galick\corref{cor1}}
\ead{amy.e.galick@wmich.edu}
\author[bu,ccs]{W.\ Klein\fnref{dec}}
\author[brown,kzoo]{Jan Tobochnik}
\author[bu,clark]{Harvey Gould}

\cortext[cor1]{Corresponding author}
\fntext[dec]{Deceased}

\affiliation[indp]{organization={Independent Researcher},
            city={Kalamazoo},
            state={Michigan},
            postcode={49048}, 
            country={USA}}
\affiliation[bu]{organization={Department of Physics, Boston University},
            city={Boston},
            state={Massachusetts},
            postcode={02215}, 
            country={USA}}
\affiliation[ccs]{organization={Center for Computational Science, Boston University},
            city={Boston},
            state={Massachusetts},
            postcode={02215}, 
            country={USA}}
\affiliation[brown]{organization={Department of Physics, Brown University},
            city={Providence},
            state={Rhode Island},
            postcode={02912}, 
            country={USA}}
\affiliation[kzoo]{organization={Department of Physics, Kalamazoo College},
            city={Kalamazoo},
            state={Michigan},
            postcode={49006}, 
            country={USA}}
\affiliation[clark]{organization={Department of Physics, Clark University},
            city={Worcester},
            state={Massachusetts},
            postcode={01610}, 
            country={USA}}

\begin{abstract}
Agent-based  models 
have become valuable tools for illuminating the
microscopic mechanisms that may 
be relevant to the development of macroscopic economic inequality. 
In this work we show the importance of the explicit consideration
of economic growth alongside the usual 
inequality-driving mechanisms of these models.
We discuss an agent-based asset-exchange model with a 
simple growth mechanism and use theory and simulations
to illustrate some important phenomena
that may arise in any growing system. 
In particular, we highlight the possibility of 
qualitatively different types of 
wealth condensation, relative and absolute, 
which can be distinguished from each other only in models that
allow for growth over time.
\end{abstract}




\end{frontmatter}



\section{\label{sec:intro}Introduction}

Economic growth refers to the set of processes by which a
greater quantity or quality of goods and services becomes
accessible in a society~\cite{roser2021}. 
How does economic growth relate to the countervailing phenomenon
of economic inequality?
Economists have proposed many theories, but to date there is
not a strong consensus.

One body of work treats growth as an independent variable 
that has a direct influence on inequality.
Piketty~\cite{piket2014} offers a well-known example of this approach.
In his telling, the overall economic growth rate 
and the rate of return on capital are the fundamental underlying
variables which determine whether a society experiences 
increasing or decreasing 
 inequality over time. When capital wealth grows faster than the 
economy as a whole, then individuals who hold capital will see their wealth increase faster than those without, and inequality increases.

Other theories suggest the opposite, that is, inequality is 
an underlying variable 
which explains growth rates. 
As Ref.~\cite{aghio1999} outlines,
the ``conventional textbook approach'' was that 
``inequality is good for incentives
and therefore good for growth.'' 
That is, in an unequal society, economic agents
are more incentivized to work hard for the disproportionate gains that
they may be able to realize, and their attendant productivity 
creates growth for the economy at large. 
However, empirical research has undermined 
the conventional theory~\cite{aghio1999,rodri2006,sachs2015}, 
suggesting instead that a high level of inequality 
tends to hinder growth in real-world economies. 

A third body of work proposes separate factors that 
influence both inequality levels and growth rates. 
For example, the advancement of technology~\cite{acemo2002}
is seen as a factor that causes growth, 
while at the same time increasing inequality 
by granting higher returns to already higher-skilled workers 
who are able to make use of the new technology. 
There are also theories that posit a negative
correlation, for example the analyses of capital markets 
in Ref.~\cite{bourg2015},
which points out that market imperfections can create inequality 
while also hindering growth. 
Other factors which have been proposed
to affect both growth and inequality include
trade and globalization~\cite{aghio1999,goldb2007}, 
organizational change and institutional development~\cite{aghio1999}, 
geography~\cite{boix2015}, 
war and violence~\cite{schei2017},
and demographic trends~\cite{clark2007,guinn2011}.

As this brief overview shows, the precise nature
of the relation between growth and
inequality remains under debate. However, it is clear that 
the question of growth must be considered 
to build a thorough understanding of the dynamics of inequality.
Yet most agent-based modeling in economics 
has neglected the concept of growth.
This weakness was discussed in 2005 by Ref.~\cite{galle2006},
which critiqued the use of
``models of statistical physics in which energy is conserved in 
exchange processes'' for economic modeling.
The authors continue: 
``[I]n the industrialised capitalist economies, 
income is most definitely not conserved.''

Since then, some econophysicists have clarified the difference
between \emph{wealth} and \emph{money}~\cite{yakov2009,yakov2016}.
Wealth should be conceptualized as
a diverse array of real goods, services, and benefits available to a
society or individual. When interactions are mutually beneficial, or
when  goods and services are invented that were previously
not available, then wealth grows. In contrast, money is
essentially an accounting device, and its conservation is a
necessary property for the accounting processes to function.
This distinction is useful and is a strong
argument for the legitimacy of models that
are conservative, as long as they are understood to be modeling
money and not abstract wealth.

Over the past few decades, both conservative and
nonconservative agent-based
models have made valuable contributions to the study of 
inequality dynamics (cf.\ recent reviews of the field in
Refs.~\cite{quang2018,yakov2022,yakov2024,green2024,axtel2025}). 
However, few models allow the total wealth to grow 
(examples include 
Refs.~\cite{ispol1998,bouch2000,scafe2004,basu2008,alis2009,
berma2017,queve2020,santr2022,kemp2022,barro2025,
villa2025,toboc2026}),
and growth in these models has generally
been treated as incidental to the primary study 
of inequality dynamics. 

We suggest that putting more   emphasis on 
growth could open up significant
new opportunities for agent-based modeling research to contribute to 
our understanding of inequality.
There has so far been a dearth of
work that focuses conceptually on wealth, not money, and
which appreciates the possibility of growth.
Although wealth is less quantifiable than money, and hence
models of wealth will be
more abstract than models of money, 
investigating the dynamics of 
wealth may be a valuable line of inquiry.
After all, people's well-being is determined by the actual goods 
and services available to them and 
not by the circulation of money to them.

Our goal in the following is to investigate
some basic ways that growth 
and inequality can interact.
The paper is organized as follows.
In Sec.~\ref{sec:rel_abs} we describe three types of system
behavior that are possible when growth is present: 
non-condensation of wealth, \rwc, and \awc. 
This set of possibilities is in contrast to conservative systems, in which
only the presence or absence of
wealth condensation can be distinguished.
The model we consider is the growth, exchange, and distribution
or GED model of Refs.~\cite{liu2021, klein2021}.
We  use simulations and theory to more thoroughly 
characterize \rwc\ in Sec.~\ref{sec:lambdaeq1}, 
and \awc\ in Sec.~\ref{sec:lambdagt1}.
Section~\ref{sec:concl} concludes with a general discussion.

\section{\label{sec:rel_abs}
Inequality in a growing system: Relative and absolute poverty}

\begin{figure*}[p]
\centering
\subfloat{(a)}
\includegraphics[width=0.45\linewidth]{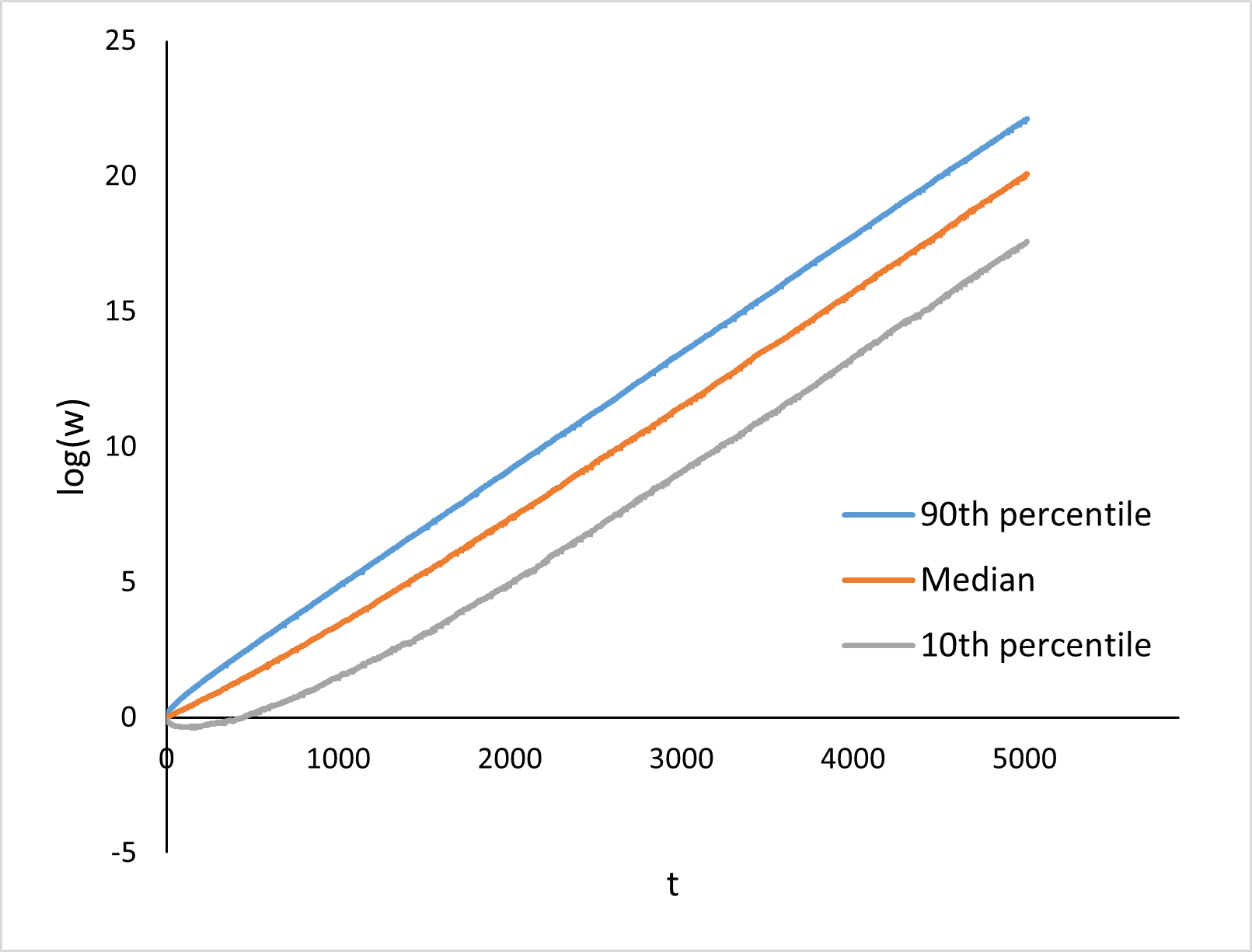}
\includegraphics[width=0.45\linewidth]{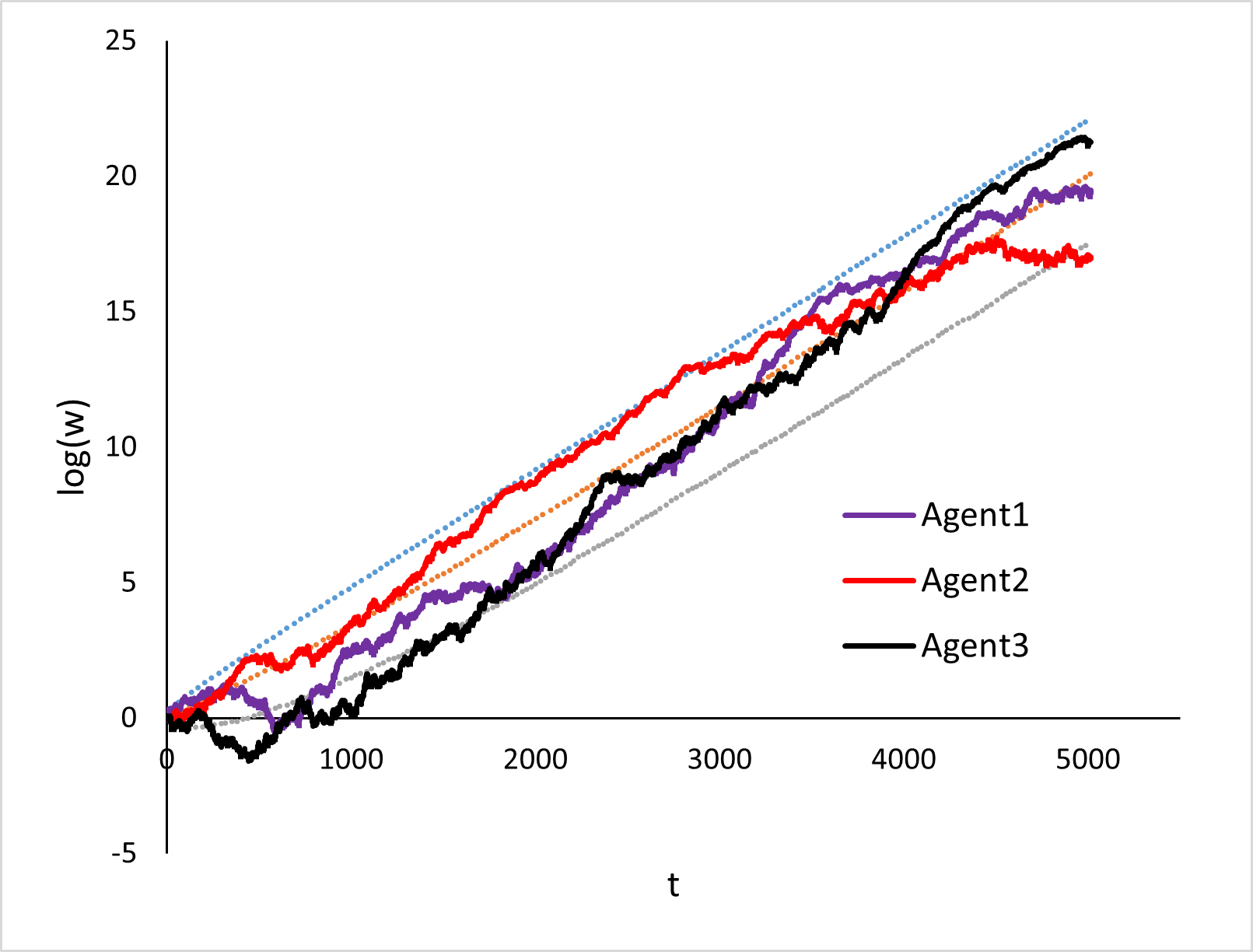}
\subfloat{(b)} \includegraphics[width=0.45\linewidth]{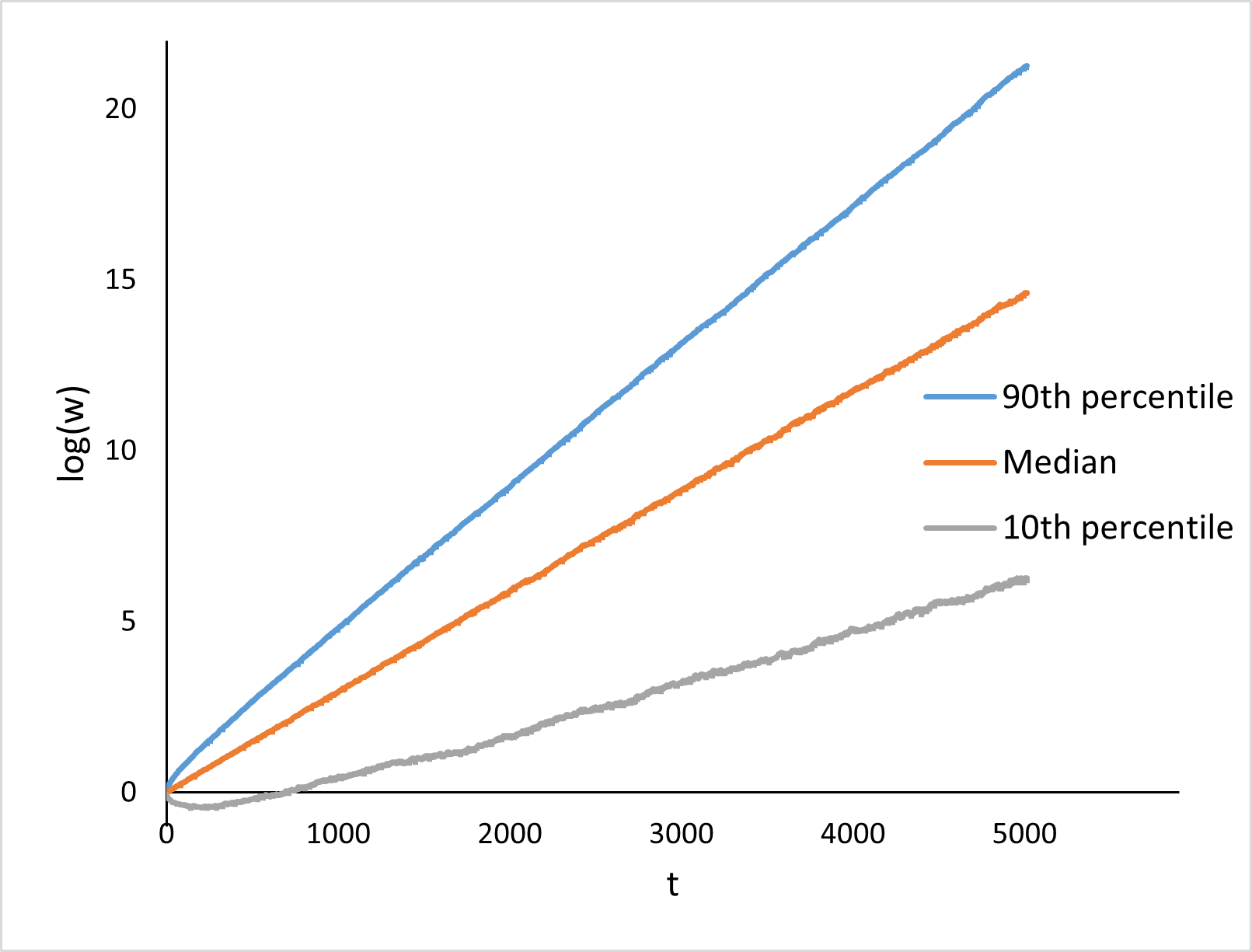}
\includegraphics[width=0.45\linewidth]{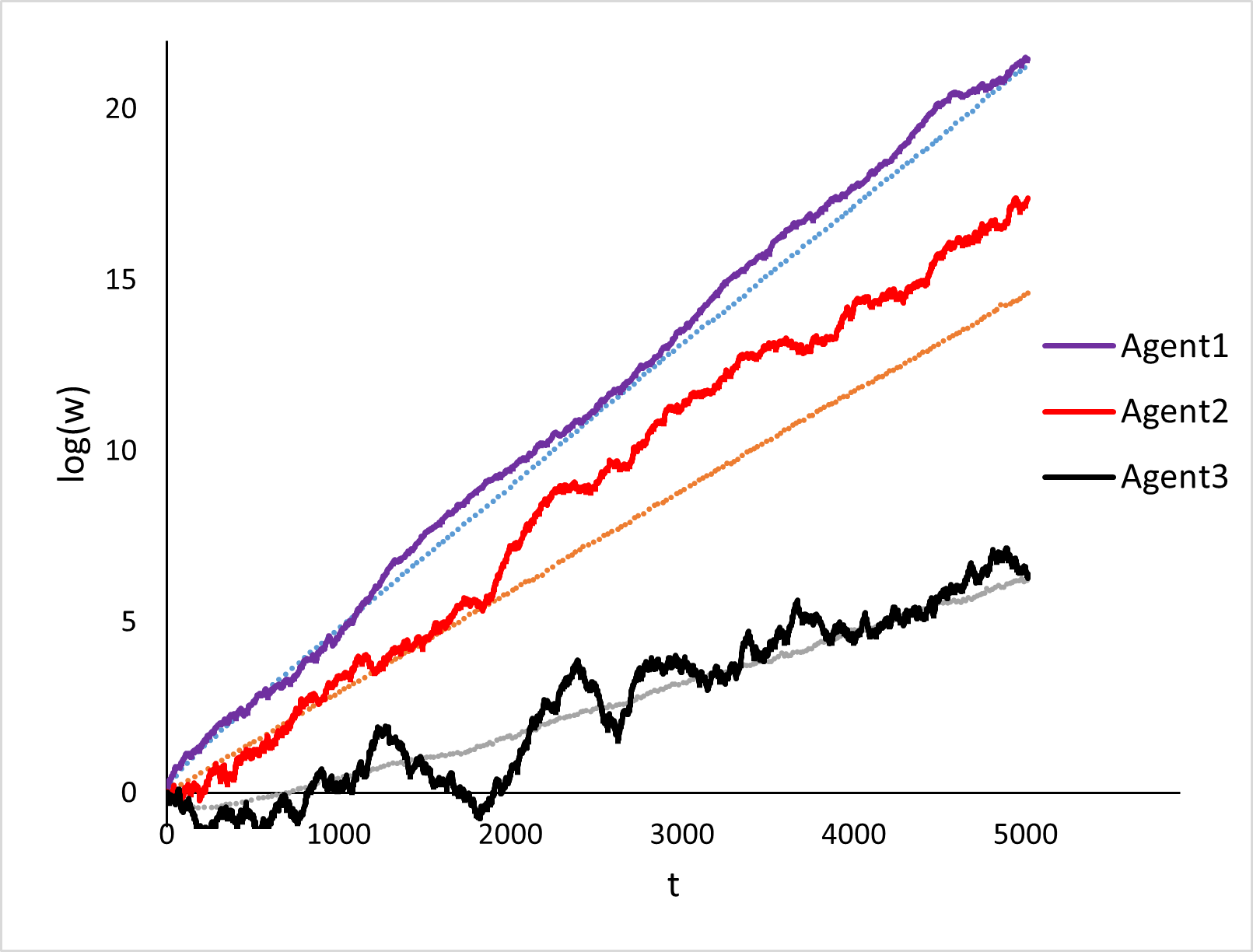}
\\
\subfloat{(c)} \includegraphics[width=0.45\linewidth]{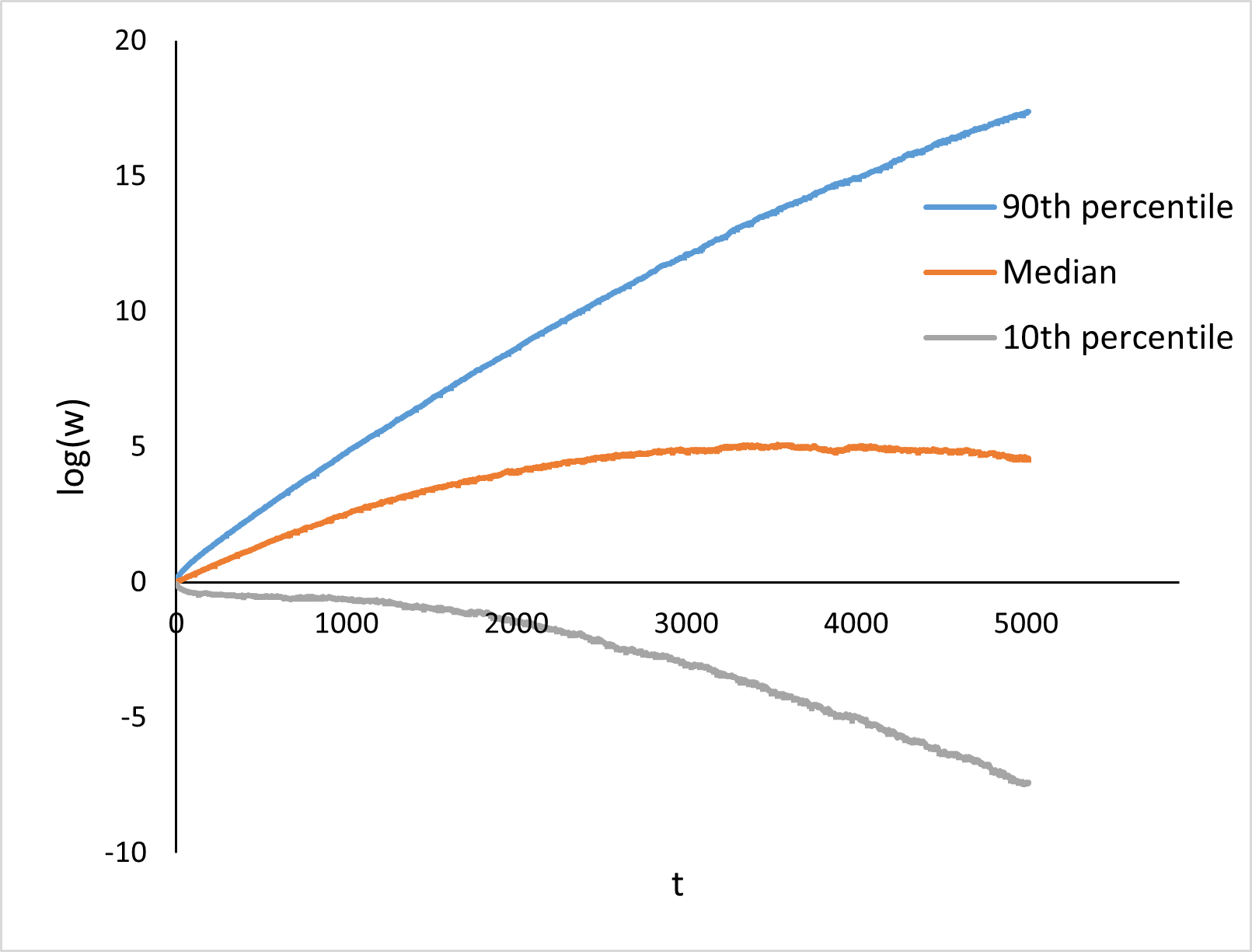}
\includegraphics[width=0.45\linewidth]{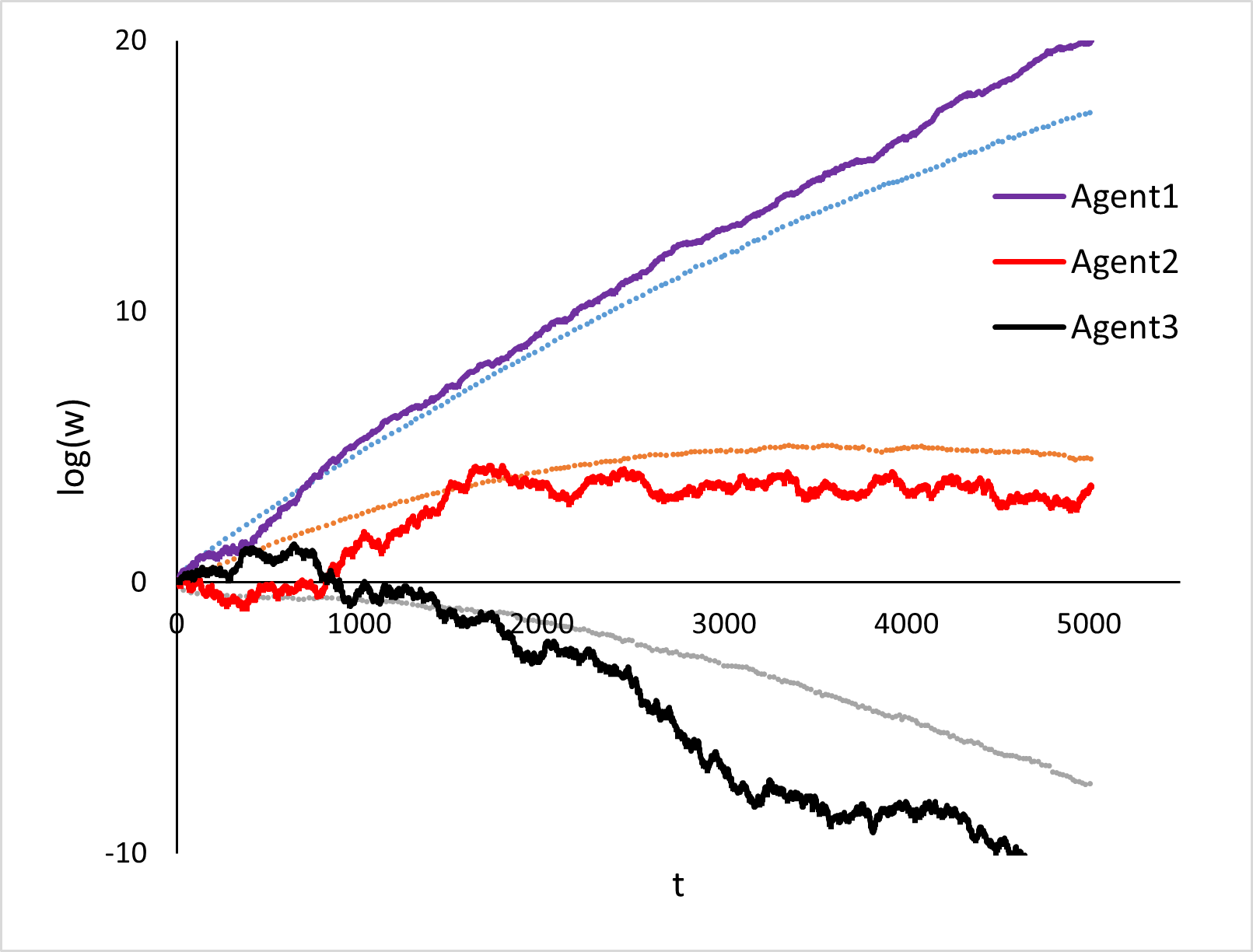}
\caption{
\label{fig:f1}
The qualitatively different behavior of
the GED model depends on $\lam$. 
(a) Non-condensation of wealth for $\lam=0.95$. 
The ranks initially diverge, and then 
the wealth of all ranks grows with the same exponential
rate of $\mu=0.01$ or 1.0\%. 
Individual agents (right panel) move through the
lower and higher ranks of the wealth distribution 
and there is economic mobility. 
(b) Relative wealth condensation for $\lambda=1.0$. 
Different ranks
increase at different exponential rates, 
with wealthier ranks experiencing faster growth.
The ranks of individual agents
are determined quickly and do not often change. 
The growth rates determined from the simulations are 
1.0\% (90th percentile), 0.7\% (median), 
and 0.4\% (10th percentile).
(c) Absolute wealth condensation for $\lambda=1.04$.
Most agents experience exponential decay in wealth 
 even though the total wealth of the system is growing. 
The growth rates at $t=5000$ are 
$0.5\%$ (90th percentile), $-0.1\%$ (median), 
and $-0.6\%$ (10th percentile).
All results are for $N=2500$, $f=0.08$, and $\mu=0.01$.}
\end{figure*}

In models with no growth, wealth condensation is defined 
simply by one agent 
capturing all of the system's wealth. 
But in a system with growth, there are two 
possible condensation outcomes which we will refer to as relative and 
absolute wealth condensation. 
In relative wealth condensation, the 
richest agent or agents capture and concentrate wealth 
at a high rate, 
separating them from the other 
agents; but because of the overall system growth, 
poorer agents enjoy growth in absolute terms over 
time, making their poverty only relative. 
In contrast, in
absolute wealth condensation, the richest agents concentrate wealth 
at a rate that exceeds the total growth, 
so that most or all other agents 
see their absolute wealth drop to zero.
Thus, in a system of increasing total wealth,
there are potentially three distinct regions of parameter space:
a region of non-condensation,
a region of relative but not absolute condensation, 
and a region of absolute 
wealth condensation. 
In the following, we will examine the distinction between 
these regimes using the GED model of Ref.~\cite{liu2021}. 

The GED model generalizes the yard-sale model of 
Ref.~\cite{chakr2002}, a classic agent-based asset exchange model
which conceptualizes all
economic activity as reducible to pairwise agent interactions.
Randomly-chosen 
pairs of agents exchange wealth with each other, 
with the direction of gain and loss determined by a coin flip. 
In the yard-sale model the amount of this 
gain/loss is constructed to be proportional 
to the wealth of the poorer agent, under the assumption 
that realistic agents only enter exchanges 
where their risk is proportional to the amount of wealth they hold.

The key result of the yard-sale model is that 
in the long-time limit, a 
single agent captures the entirety of the system's wealth, 
even though the winner of each exchange is determined by a 
fair coin flip~\cite{bogh2015,chorr2016,card2023}.
This phenomenon is often referred to
as wealth condensation.
Several authors have proposed adding mechanisms to 
the yard-sale model to prevent the occurrence of
wealth condensation, including taxation~\cite{bogh2015,li2019},
population change~\cite{alis2009},
multi-party trades~\cite{baner2026},
biased coin flips~\cite{mouka2007,villa2025},
and in the GED model~\cite{liu2021}, a growth and distribution mechanism.

The GED model prescribes that 
the total wealth of the
system grows by a factor of $(1+\mu)$ at each unit of time,
defined as $N$ yard-sale exchanges. 
The additional wealth is distributed, so that
each agent sees an increase in their individual wealth,
according to  
\begin{equation}
\Delta w_i(t) = \mu \frac{w_i^{\lambda}(t)}{\sum^N_{j=1}w_j^{\lambda}(t)} \sum_{j=1}^{N}w_j(t).
\label{eqn:dist}
\end{equation}
The parameter $\lam > 0$ controls how favorable
the distribution step is for richer versus poorer agents;
$\mu > 0$ is the growth parameter;
and $w_i(t)$ is the wealth of agent $i$ at time $t$. 
$N$ exchanges is equivalent to one time step, and after each
time step, the wealth of each agent is rescaled so that 
the total system wealth remains the same. 
The main result for this model with rescaling is
a phase transition in $\lambda$: for $\lambda < 1$ there is
no wealth condensation, but for $\lambda \geq 1$
wealth condensation occurs~\cite{liu2021}.

Following Ref.~\cite{liu2021}, we will use Monte Carlo 
simulations of the GED model to generate  data,
but we will eschew the rescaling step and instead allow
the wealth of the system to grow over time.
The system is initialized by assigning 
each agent one unit of wealth, so that for $N$ agents 
the total wealth at $t=0$ is $N$.
Each time step takes the following form:
\begin{enumerate}
\item Randomly select $N$ pairs of agents and exchange wealth
within each pair, where the amount of wealth transferred 
is equal to the poorer agent's wealth multiplied by 
the parameter $f$, $0 < f < 1$; the 
winner of the exchange is determined by a fair coin flip.
\item New wealth in the amount of $\mu\sum_{j=1}^N{w_j}$ is created.
\item A share of the new wealth is distributed to each of the agents 
according to Eq.~(\ref{eqn:dist}).
\end{enumerate}
Results for three values of $\lam$ are shown in Fig.~\ref{fig:f1}.
For $\lambda < 1$ [Fig.~\ref{fig:f1}(a)]
there is no wealth condensation. 
There is an initial relaxation time during which the 
poorer and richer wealth ranks, illustrated by the 10th and 90th
percentiles of the wealth distribution, move away from
the median.
After this initial relaxation time,
all ranks of the wealth distribution grow at the same exponential rate,
individual agents move through the different ranks,
and the average rescaled wealth distribution no longer changes with time.

In contrast, for $\lambda \ge 1$ the wealth condenses. 
Exchanges cause some agents to 
become richer and some to become poorer. 
The distribution mechanism reinforces 
this inequality by adding disproportionately more wealth to  
agents who already have more. 
Different ranks of the wealth distribution 
no longer grow at the same exponential rate. 
Instead, the wealthiest ranks 
grow the fastest, and their separation from the poorer ranks
increases exponentially. 
After some time the result is a wealth distribution where poorer 
agents have a vanishingly small probability of ever 
overtaking a richer agent, and everyone's rank becomes fixed.
The system gives rise to wealth condensation.

We can further distinguish between relative 
and absolute wealth condensation. 
If the wealth condensation is relative, the poverty experienced 
by the poorest agents is only relative, as 
their wealth still grows exponentially   
over long time scales. 
Figure~\ref{fig:f1}(b) illustrates a $\lambda=1$ system
where both the richest and poorest ranks 
increase exponentially, but not at the same rate---the 
spread of the 
wealth distribution becomes wider over time. As seen in 
the right panel, the ranks separate from each other,
each agent eventually becomes stuck at a particular rank 
and their wealth grows at a rate determined by their rank. 

In contrast, for absolute wealth condensation, 
most agents do not have their wealth increase as the system evolves. 
Figure~\ref{fig:f1}(c) with $\lambda > 1$
illustrates that
the agents quickly settle into a fixed hierarchy 
that does not change much, 
and the poorer agents have their 
absolute wealth approach zero. 
The richest ranks 
capture the entire exponential growth of the system and the 
rest of the agents do not benefit from the growth at all. 
Thus in real economic terms, there is a highly salient difference
between relative and absolute wealth condensation, and 
agent-based models can
distinguish between them only 
if the growth of the system is modeled explicitly,
without rescaling.

\section{\label{sec:lambdaeq1}
Relative wealth condensation}

We now analyze the nature of wealth condensation
more closely for $\lam=1$.
The main quantities of interest are the exponential growth rates 
experienced by different ranks. 
To describe these growth rates, we introduce the 
notation $w_q$ to designate the wealth
of the agent at quantile $q$ of the distribution. For example,
$w_1$ is the wealth of the richest agent, $w_{1/2}$ is
the wealth of the median agent, and $w_{1/N}$ is
the wealth of the poorest agent.

For $\lambda=1$, we can obtain the same outcome
by performing exchanges and growth simultaneously, instead of 
performing all $N$ exchanges and then a separate growth step. 
To facilitate our analysis, we therefore
introduce a finer time variable $\sts$.
At each $\sts$ time step, a single randomly-chosen 
pair of agents exchange wealth
and then all agents experience a small increase of wealth
by a factor of $(1+\mu_\sts)$. 
To ensure that the growth after $N$ exchanges,
$(1+\mu_\sts)^N$,
is equal to $1+\mu$ as desired for equivalence with our usual 
definition of time, we set
\begin{equation}
\mu_\sts = (1+\mu)^{1/N} - 1.
\label{eqn:mutheta}
\end{equation}

We first discuss the evolution of the poorest agent's wealth, 
which we designate as $w_0$ for convenience. Because 
this agent is the poorer of the pair during any exchange,
the amount of wealth at risk is $f w_0$ regardless of
the other agent's wealth.
Also, because economic mobility eventually drops to zero 
for $\lambda=1$~\cite{liu2021},
we may assume
that the poorest agent at a particular time will
remain the poorest agent at the next time step.

The difference equation for the evolution of the poorest agent's
wealth over one $\sts$ time step is
\begin{equation}
\Delta w_0 = w_0(\sts+1) - w_0(\sts) = \eta_0 f w_0(\sts) + \mu_\sts w_0(\sts),
\label{eqn:diffpoorest}
\end{equation}
where the random variable $\eta_0$ takes the values
\begin{equation}
\eta_0 =
 \begin{cases}
 +1, & \mbox{probability } (N-1)/N^2 \\
 -1, & \mbox{probability } (N-1)/N^2 \\
 0, & \mbox{probability } 1-2(N-1)/N^2. \\
 \end{cases}
\label{eqn:eta0}
\end{equation}
The $\mu_\sts w_0(\sts)$ term in Eq.~\eqref{eqn:diffpoorest} represents the growth 
and distribution, while the $\eta_0 f w_0(\sts)$ term
represents the random effect of a single wealth exchange. 
The cases $\eta_0= \pm 1$
correspond to the poorest agent being randomly selected
as either the winner or the loser of the exchange, each of which
occurs with probability $(1/N)[(N-1)/N]$. 
The case $\eta_0=0$ corresponds to the outcome where 
the poorest agent is
not randomly selected to trade at all,
and hence its wealth does not change.

Because $\mathbb{E}[\eta_0]=0$, $w_0$ can  be well modeled by
the continuous approximation of Eq.~\eqref{eqn:diffpoorest} using
standard Brownian motion $B(\sts)$:
\begin{equation}
dw_0 = w_0 (\mu_\sts d\sts + \sigma_0 dB_\sts),
\label{eqn:dw0}
\end{equation}
where $\sigma_0$ is defined by
\begin{equation}
\sigma_0^2 = \var(\eta_0 f) = \frac{2f^2(N-1)}{N^2}.
\label{eqn:sigma0}
\end{equation}

Equation~\eqref{eqn:dw0} is the equation for
geometric Brownian motion with a drift and can be solved
using It\^o calculus~\cite{steel2001}. 
The solution is the geometric Brownian motion process given by
\begin{equation}
w_0(\sts) = w_0(0) \exp \left[ 
 \left( \mu_\sts - \frac{\sigma_0^2}{2} \right) \sts + \sigma_0 B(\sts) 
 \right].
\label{eqn:dw0sol}
\end{equation}
From Eq.~\eqref{eqn:dw0sol} we find that if 
$\mu_\sts > \sigma_0^2/2$,
the poorest agent experiences exponential growth and therefore only
relative poverty. In contrast, if $\mu_\sts < \sigma_0^2/2$, 
there is exponential decay and 
at least one agent in the system experiences absolute poverty. 
From Eqs.~\eqref{eqn:mutheta} and \eqref{eqn:sigma0}, we see that
the growth rate $(\mu_\sts - \sigma_0^2/2)$
depends on $N$ and decreases with increasing $N$, 
which implies that the poorest agent in a larger system
loses its wealth faster than the poorest agent in a 
system with fewer agents. 

The derivation of Eq.~\eqref{eqn:dw0sol} also illuminates the
mechanism by which wealthier agents experience more
growth (or less decay). Because they are richer,
they have a nonzero probability of entering into exchanges 
where the amount of wealth at risk is smaller 
than the fraction of their own wealth $f w_q$. 
Hence, the noise $\eta$ in their difference equations 
has a smaller variance
than $\sigma_0^2$ in Eq.~\eqref{eqn:sigma0}, which from
Eq.~\eqref{eqn:dw0sol} causes their effective
growth rate to be closer to $\mu_\sts$. 
We next describe this result more precisely.

Like the poorest agent
with wealth $w_0$, the agent with $w_q(\sts)$ 
may or may not enter into an
exchange at time $\sts$. Unlike the
poorest agent, when they do trade, their amount at risk  varies
depending on the wealth of the other agent. 
The amount traded by the agent at quantile $q$ 
can be any of the following:
\begin{enumerate}[(a)]

 \item $f w_q(\sts)$ with probability $2(1-q)/N$. 
 Agent $q$ is chosen to trade
 and is the poorer of the randomly selected pair;
 
 \item $f w_p(\sts)$ with probability $2/N^2$ for each 
 of the values $p=1/N$, $2/N$, \ldots, $(qN-1)/N$, that is,
 for each possible quantile $p<q$. Agent $q$ and agent $p$
 are the pair selected to trade, and agent $q$ is the richer agent;
 
 \item $0$ with probability $1-2(N-1)/N^2$.
 Agent $q$ is not among the randomly selected pair.

\end{enumerate}

We can use this enumeration to write a more general version of
Eqs.~\eqref{eqn:diffpoorest} and \eqref{eqn:eta0}:
\begin{equation}
\Delta w_q(\sts) = w_q(\sts+1) - w_q(\sts) 
 = \eta_q(\sts) f w_q(\sts) + \mu_\sts w_q(\sts).
\label{eqn:diff_wq}
\end{equation}
The random variable $\eta_q(\sts)$ takes the values
\begin{equation}
\eta_q(\sts) =
 \begin{cases}

 \pm \dfrac{w_{1/N}(\sts)}{w_q(\sts)}, & \mbox{probability } 1/N^2 \\
 \pm \dfrac{w_{2/N}(\sts)}{w_q(\sts)}, & \mbox{probability } 1/N^2 \\
& \vdots \\
 \pm 1, & \mbox{probability } (1-q)/N \\
 0, & \mbox{probability } 1-2(N-1)/N^2 \\
 \end{cases}
\label{eqn:eta_q}
\end{equation}
As before, we can take the continuous approximation
and rewrite Eq.~\eqref{eqn:diff_wq} and its solution as
\begin{align}
dw_q & = w_q (\mu_\sts d\sts + \sigma_q(\sts) dB_\sts),
\label{eqn:dwq} \\
\sigma_q^2(\sts) & = \var(\eta_q(\sts) f),
\label{eqn:sigma_q} \\
w_q(\sts) & \sim \exp \left[ \left( \mu_\sts - \frac{\sigma_q^2(\sts)}{2} \right) \sts + \sigma_q(\sts) B(\sts) \right].
\label{eqn:dwqsol}
\end{align}

Because the ratio $w_{p}(\sts) / w_q(\sts)$ 
in Eq.~\eqref{eqn:eta_q} is less than 1 for each $p<q$, 
we have $\var(\eta_q(\sts)) < \var(\eta_p(\sts))$ 
for all $p<q$, and we conclude that richer
agents experience less variability from the
exchanges (proportional to their wealth) and hence 
$\sigma^2_q(\sts) < \sigma^2_p(\sts)$. We use this inequality in 
Eq.~\eqref{eqn:dwqsol} to find
\begin{equation}
\lim_{\sts \to \infty} \dfrac{w_p(\sts)}{w_q(\sts)} = 0, \mbox{ when } p<q.
\label{eqn:wp_wq_lim}
\end{equation}

The meaning of Eq.~\eqref{eqn:wp_wq_lim} is that as the
$\lam=1$ system evolves, 
each agent has effectively zero wealth in
comparison to the next agent above it
in the limit as $t \to \infty$, and
every agent is essentially unaffected by exchanges
with any poorer agents. 
We conclude that
$\eta_q = \lim_{\sts \to \infty} \eta_q(\sts)$ is given by
\begin{equation}
\eta_q =
 \begin{cases}
 \pm 1, & \mbox{probability } (1-q)/N \\
 0, & \mbox{probability } 1-2(1-q)/N, \\
 \end{cases}
\label{eqn:etaq_lim}
\end{equation}
and 
\begin{equation}
 \sigma^2_q = \lim_{\sts \to \infty} \sigma^2_q(\sts) = \var(\eta_q f) = \frac{2f^2(1-q)}{N}.
\label{eqn:sigmaq_lim}
\end{equation}
The long-time limit trajectory of every agent can therefore be
specified in terms of its quantile $q$, and is given by
\begin{equation}
w_q(\sts) \sim \exp \left[ \left( \mu_\sts - \frac{\sigma_q^2}{2} \right) \sts + \sigma_q B(\sts) \right].
\label{eqn:lambdaeq1sol}
\end{equation}

We conclude that for $\lam=1$, there is a well-defined separation
between agents who
experience exponential decay in the long-time limit 
and those who experience 
exponential growth: the separation occurs at the quantile
$q$ for which $\sigma_q^2/2 = \mu_\sts$.
The original yard-sale model is the
special case where $\mu = 0$. In that case, the richest
agent with $q=1$ and $\sigma_q^2=0$ has a 
long-term growth rate approaching 0, while all other agents
have $\sigma_q^2 > 0$ and so experience exponential decay.
This result for the yard-sale model was presented in terms of rank
in Ref.~\cite{kobay2016}.

\begin{figure*}[h]
\centering
\subfloat{(a)}
\includegraphics[width=0.45\linewidth]{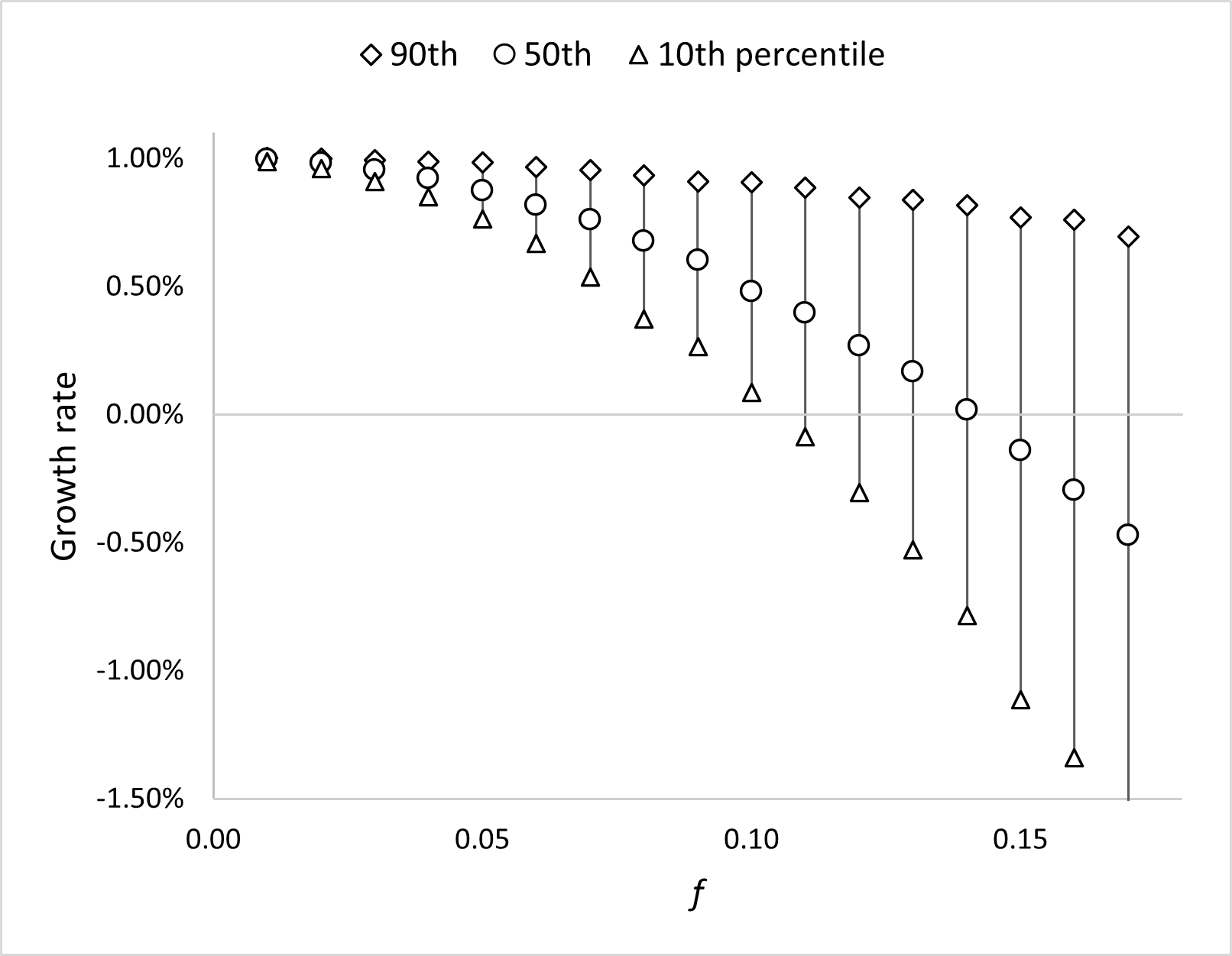}
\subfloat{(b)}
\includegraphics[width=0.45\linewidth]{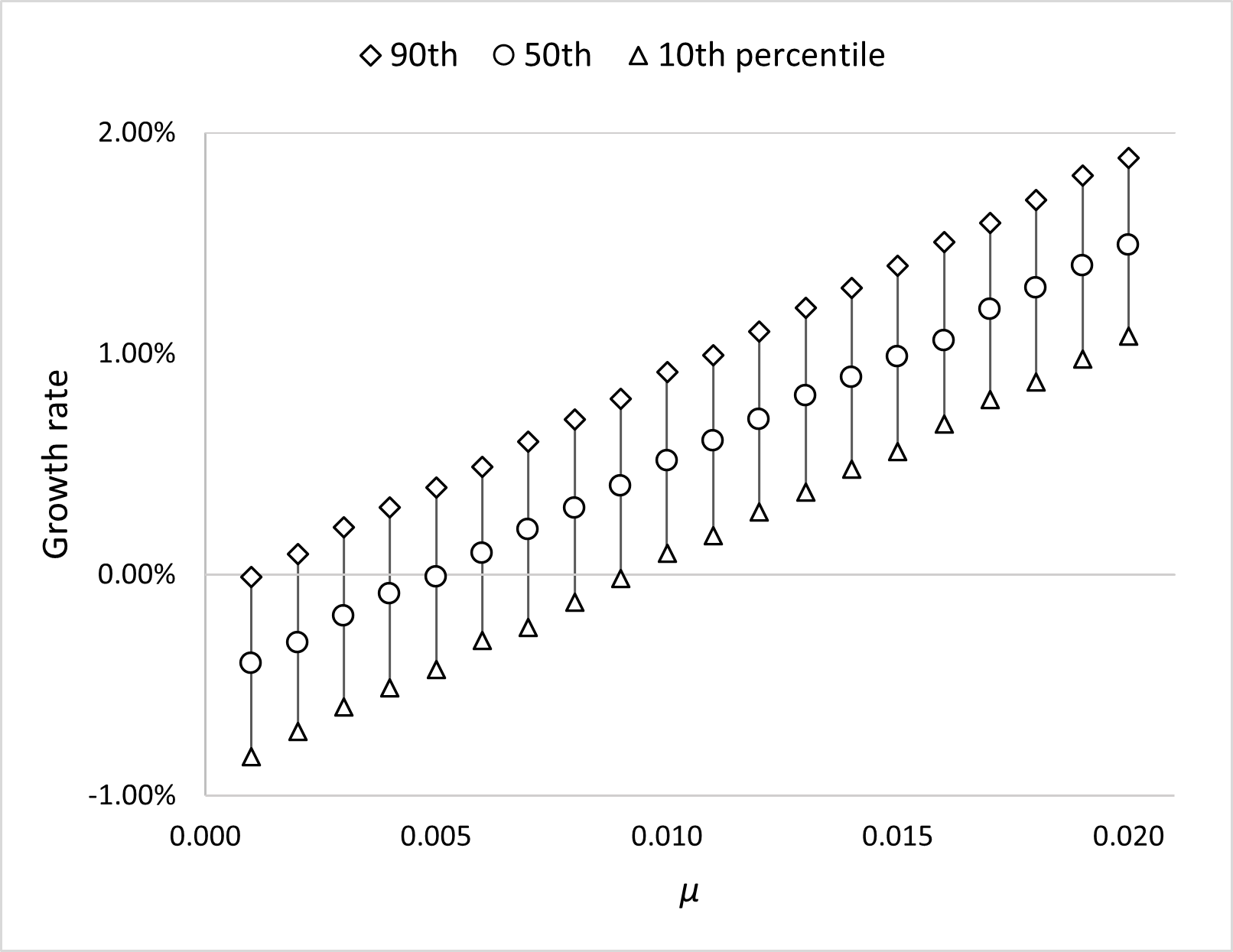}
\caption{
\label{fig:f2}
Relative wealth condensation can occur for $\lambda=1$; 
the values of $\mu$ and $f$
affect the sign and magnitude of the growth rates of different ranks.
(a) Growth rates as a function of $f$ for $\mu=0.01$.
If $f$ is sufficiently small, all agents 
experience positive exponential growth.
As the value of $f$ is increased, more   agents
experience exponential decay. 
(b) Growth rates as a function of $\mu$ for $f=0.1$.
If $\mu$ is sufficiently large, all agents
experience exponential growth.
Decreasing the value of $\mu$ causes more and more
agents to experience exponential decay. 
Plotted values are the exponential growth rates of the 
10th, 50th, and 90th percentiles ($q=0.1$, $q=0.5$, and $q=0.9$) 
at $t=20,000$
and averaged over $20$ independent simulation runs 
with $N=2500$.
These results are consistent with Eq.~\eqref{eqn:lambdaeq1sol}.
}
\end{figure*}

Figure~\ref{fig:f2} summarizes the dynamics for
$\lam=1$ and different $\mu$ and $f$ values.
As is apparent from Eqs.~\eqref{eqn:sigmaq_lim} and \eqref{eqn:lambdaeq1sol},
increasing $f$ leads to slower growth 
(or faster decay) for all agents except the richest ($q=1$). 
As seen in Fig.~\ref{fig:f2}(a), the growth/decay rate is 
proportional to $-f^2$, and is also
proportional to $(1-q)$, so that poorer quantiles are more severely
impacted by increases in $f$. 
Figure~\ref{fig:f2}(b) shows how increasing the growth rate
$\mu$ leads to faster growth for all agents; the
effect is linear in $\mu$ and all quantiles' growth rates
increase by the same amount.
These simulation results closely match the theoretical
prediction of Eq.~\eqref{eqn:lambdaeq1sol}, after we  
  multiply by $N$ to convert from growth rates in the
$\sts$ time scale to growth rates in the $t$ time scale.
The relative errors are generally less than 5\% between the
Fig.~\ref{fig:f2} data (an average from 20 simulation runs)
and the predicted values using Eq.~\eqref{eqn:lambdaeq1sol}.

\section{\label{sec:lambdagt1}
Absolute poverty for all but one}

For $\lambda>1$ the main question
  is whether relative wealth condensation is still
possible to achieve. Can agents
other than the very richest one still enjoy long-term growth
in wealth, under conditions that are less favorable than
$\lambda=1$?

In the following, we answer this question in the negative.
For $\lambda>1$, the relative wealth $w_i/\sum_{j=1}^N w_j$
and the absolute wealth $w_i$ both vanish for $t \to \infty$
for all agents except the single richest one. 
For non-richest agents the growth $\Delta w_i$ approaches zero and in the 
long-time limit, they no longer benefit at all from the 
total system growth, but rather are subjected to the 
wealth-condensing dynamics of the yard-sale model.

We will use the GED model's usual definition of time
in which each time step has two parts: 
(1) $N$ yard-sale exchanges are performed, which causes diverse
exponential decay across the wealth distribution,
as  in Eq.~(\ref{eqn:dwqsol}) with $\mu_\sts=0$; 
and (2) the wealth of each agent $w_i$ grows by $\Delta w_i$ 
as  in Eq.~\eqref{eqn:dist}.

To demonstrate that absolute wealth condensation always occurs,
we first examine step~2, which is where 
the $\lambda>1$ system differs from $\lambda=1$.
Suppose that we have a population of
agents with differing amounts of wealth, 
and one single richest agent. 
Without loss of generality we may write
$w_1 \leq w_2 \leq \cdots \leq w_{N-1} < w_N = w_{\max}$.

We first note that \emph{relative} wealth 
condensation occurs in a system driven by step~2 alone, as
 can be demonstrated by examining the rescaled system.
We define the relative wealth
\begin{equation}
p_i = \frac{w_i}{\sum_{j=1}^{N} w_j},
\end{equation}
and find from Eq.~\eqref{eqn:dist} for $\Delta w_i$ that
\begin{equation}
 \frac{dp_i}{dt} = \mu \left(
 \frac{p_i^\lambda}{\sum_{j=1}^{N} p_j^\lambda} - p_i
 \right),
\end{equation}
where we used the fact that 
$dw_i(t)/dt \sim \Delta w_i(t)/\Delta t$, with $\Delta t = 1$.
Now consider the $N$-dimensional vector field
\begin{equation}
\vec{f}(\vec{p}) = \frac{d\vec{p}}{dt}
\end{equation}
through which the trajectories of the rescaled system flow.
The domain of the system is the probability simplex
$\sum_j p_j = 1$, and given our assumption about the
richest agent, we wish to consider initial conditions in
a region $R$ where $\max_j \{ p_j \} = p_N$ and
$p_i < p_N$ for all $i \neq N$.

The outcome of complete relative wealth condensation 
corresponds to the corner point of the simplex where 
$p_N = 1$ and all other $p_i = 0$. 
Clearly, this is a steady state point for the
system. We want to show that in fact it is an asymptotically
stable point: all trajectories starting in the
region $R$ of the simplex approach this point as $t \to \infty$.

To do so, we introduce the 
strict Lyapunov function~\cite{lyapu1992}
\begin{equation}
 V(\vec{p}) = 1 - p_N.
\end{equation}
We have $V(\vec{p}) \geq 0$ everywhere, and $V(\vec{p}) = 0$
only at the steady state point in the corner of the simplex.
The trajectory derivative of $V$ satisfies
\begin{align}
 \frac{d}{dt} V(\vec{p}(t)) &=
 \frac{\partial V}{\partial p_1} f_1(\vec{p})
 + \frac{\partial V}{\partial p_2} f_2(\vec{p})
 + \cdots
 + \frac{\partial V}{\partial p_N} f_N(\vec{p})\\
 &= -\mu \left(\frac{p_N^\lambda}{\sum_j p_j^\lambda} - p_N \right) < 0.
\end{align}

So for all trajectories with initial conditions located
in $R$, the value of $V$ strictly decreases over time,
and because both $V$ and $\vec{f}$
are continuous in $\vec{p}$, the trajectory approaches the point
where $V(\vec{p}) = 0$, namely, the simplex corner representing
complete relative wealth condensation.

We therefore see that step~2 alone 
(the growth and distribution step)
will create relative poverty for all agents but one
in a system where any level of inequality already exists.
This behavior is in contrast to $\lambda = 1$, where relative
poverty for poor agents is created only by the detrimental effect 
of the yard-sale exchanges of step 1.

Now we can use the fact of relative condensation
to show that $\Delta w_i \to 0$,
even though the total wealth available is growing
exponentially. More specifically, we will verify that the fraction
$w_i^\lambda / \sum_{j=1}^N w_j^\lambda 
= p_i^\lambda / \sum_{j=1}^N p_j^\lambda$ 
decays exponentially at a rate
that exceeds the exponential growth of $\sum_{j=1}^N w_j$, 
which has growth rate $\mu$. 
We define $z(t) = \sum_{j=1}^N [p_j(t)]^\lambda$ and find
\begin{equation}
 \frac{dz}{dt} = 
 \mu \lambda \left( \frac{1}{z} \sum_j p_j^{2\lambda - 1} - z \right).
\end{equation}
Because $\vec{p}$ goes to a corner of the simplex, we know that
$z \to 1$ and $dz/dt \to 0$ as $t \to \infty$. We next define
\begin{equation}
 r_i = \frac{p_i^\lambda}{\sum_j p_j^\lambda} = \frac{p_i^\lambda}{z}
\end{equation}
and calculate
\begin{align}
 \frac{dr_i}{dt} &= \frac{\lambda \mu p_i^\lambda}{z}
 \left( \frac{p_i^{\lambda-1}}{z} - 
 \frac{\sum_j p_j^{2\lambda - 1}}{z^2} \right)\\
 &= \lambda \mu r_i 
 \left( \frac{p_i^{\lambda-1}}{z} - 
 \frac{\sum_j p_j^{2\lambda - 1}}{z^2} \right).
\end{align}

Because $p_N \to 1$ and $p_i \to 0$ for all $i \neq N$, we see that
for the richest agent,
\begin{equation}
 \frac{dr_N}{dt} \to 0
\end{equation}
while for the rest of the agents
\begin{equation}
 \frac{dr_i}{dt} \to - \lambda \mu r_i.
\label{eqn:rdecay}
\end{equation}

For the richest agent, 
$r_N = p_N^\lambda / \sum_j p_j^\lambda$ approaches the
constant trajectory $r_N(t) = 1$ because this agent captures nearly
the entirety of the system's wealth; 
$r_i$ for the remaining agents approaches 
an exponential decay trajectory
$ r_i \sim \exp ( -\lambda \mu t)$, 
a solution of the differential
equation in Eq.~(\ref{eqn:rdecay}). Because
\begin{equation}
 \Delta w_i = \dfrac{w_i^\lambda}{\sum_{j=1}^N w_j^\lambda} \mu \sum_{j=1}^N w_j = \mu r_i \sum_j w_j,
 \end{equation}
 with
\begin{align}
 r_i(t) &\sim \exp ( -\lambda \mu t),\\
 \sum_j w_j(t) &\sim \exp (\mu t),
\end{align}
the overall effect is exponential decay, and we have
$\Delta w_i \to 0$ for all agents but one.

Finally, we consider the outcome of a 
system evolving according to both
steps~1 and 2. The yard-sale exchanges
cause the wealth distribution to become unequal 
and eventually one clear
leader emerges. Setting $\lambda > 1$ does not change which agent
rises to the top, but only accelerates their rise 
compared to $\lambda = 1$. Over time, the growth
$\Delta w_i$ of all the other agents vanishes, 
because as we have seen, $\Delta w_i$ vanishes 
even in a system with no exchanges, and a system with exchanges 
is even less favorable to the non-richest agents. 
Hence, we can conclude that in the long-time limit, 
non-richest agents no longer benefit from the
growth of the system, but instead follow the 
exponential decay trajectories
of the  yard-sale model. 
The richest agent captures the entirety of the
growth, and we find \awc.

\subsection{\label{sec:finite}
Finite times}

\begin{figure*}[h!]
\subfloat{(a)}
\includegraphics[width=0.43\linewidth]{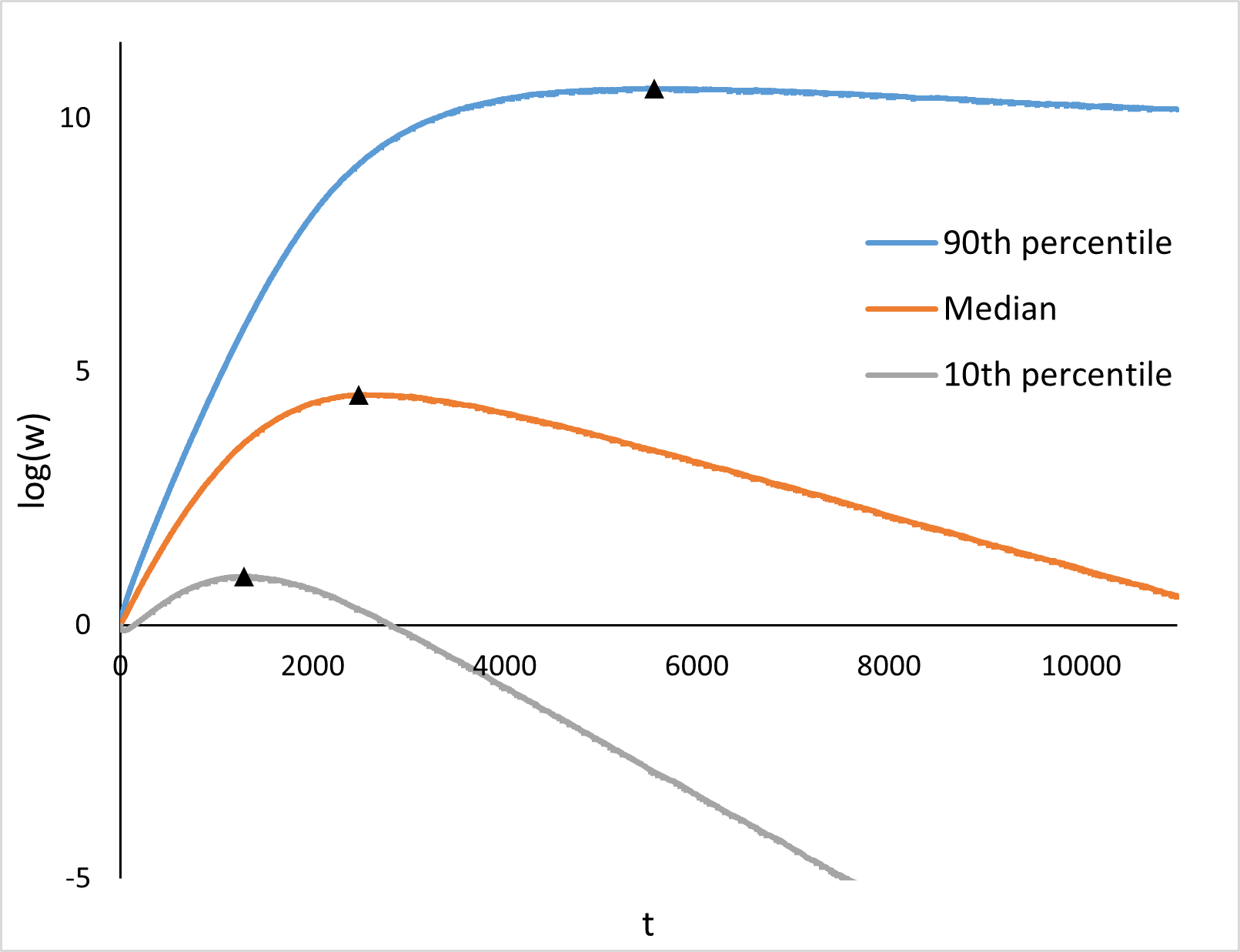}
\hfill
\subfloat{(b)}\includegraphics[width=0.43\linewidth]{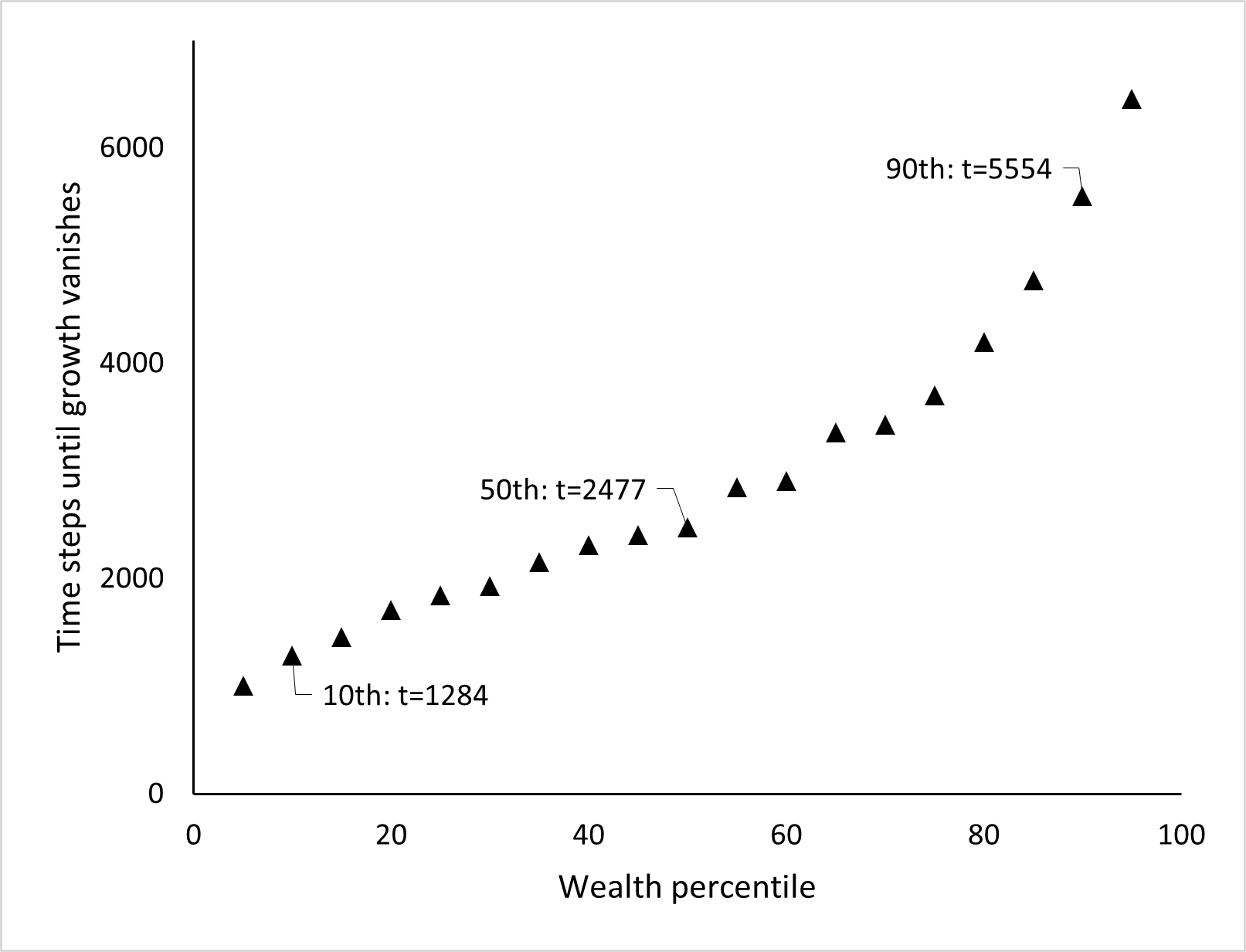}
\caption{
\label{fig:f3}
(a) Evolution of the wealth of various agents in 
the GED model with $N=2500$, $\lambda=1.1$, $f=0.05$, and
$\mu=0.01$; the results are averaged over 20 runs.
Although the wealth of all agents but one 
goes to zero as $t\to\infty$ for $\lam > 1$, most agents 
experience some growth initially.
(b) Times at which each percentile 
reaches its maximum wealth, i.e., the time when
its growth rate is zero.
This time is greater for agents with greater wealth, 
and goes to $t=\infty$ as the 
100th percentile 
is approached (the richest agent experiences positive growth indefinitely).
Short-term growth is maintained for $t\le 1284$
at the 10th percentile ($q=0.1$), $t\le 2477$ at the median ($q=0.5$), 
and $t\le 5554$ at the 90th percentile ($q=0.9$).
}
\end{figure*}

\begin{figure*}[h!]
\subfloat{(a)}\includegraphics[width=0.43\linewidth]{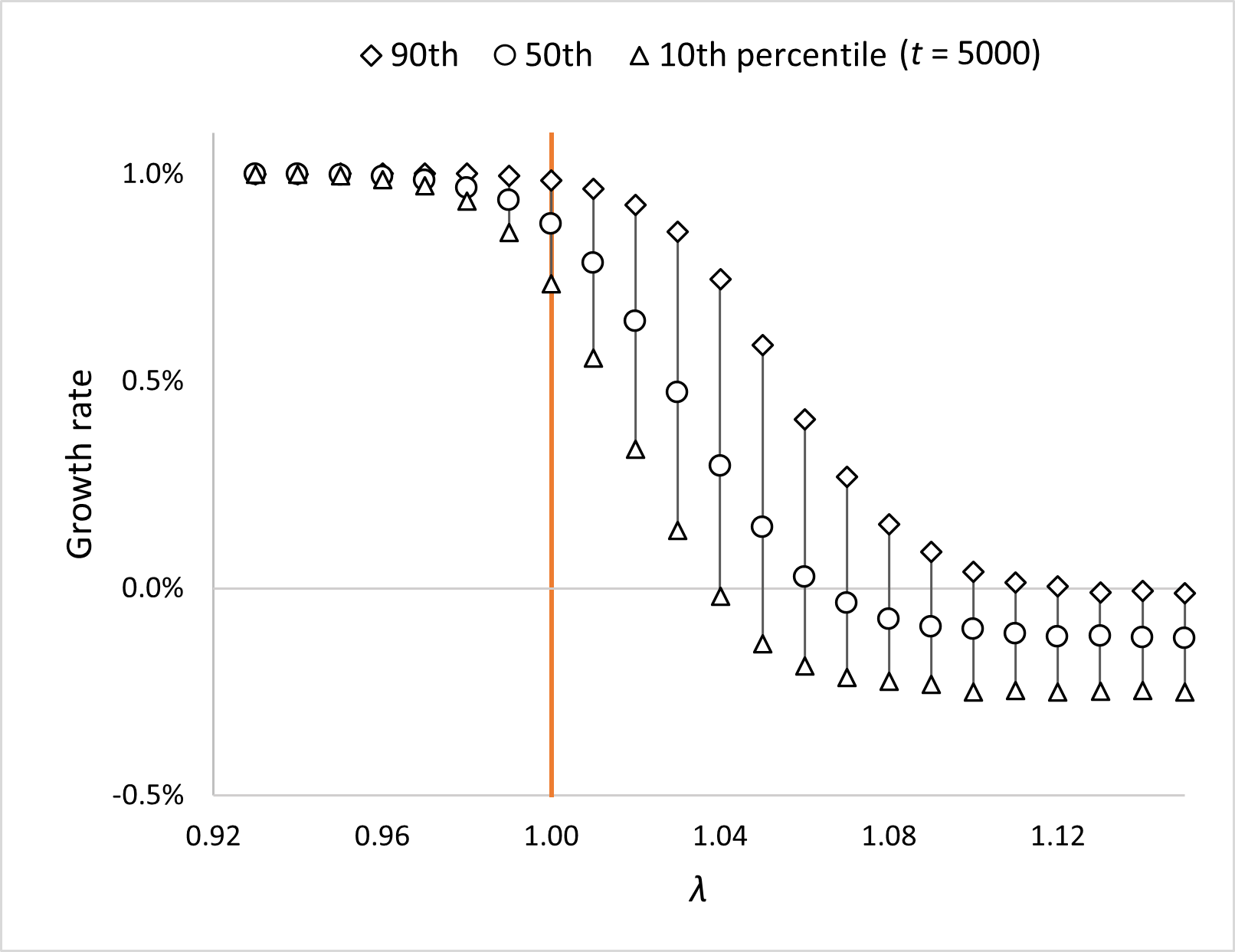}
\hfill
\subfloat{(b)}\includegraphics[width=0.43\linewidth]{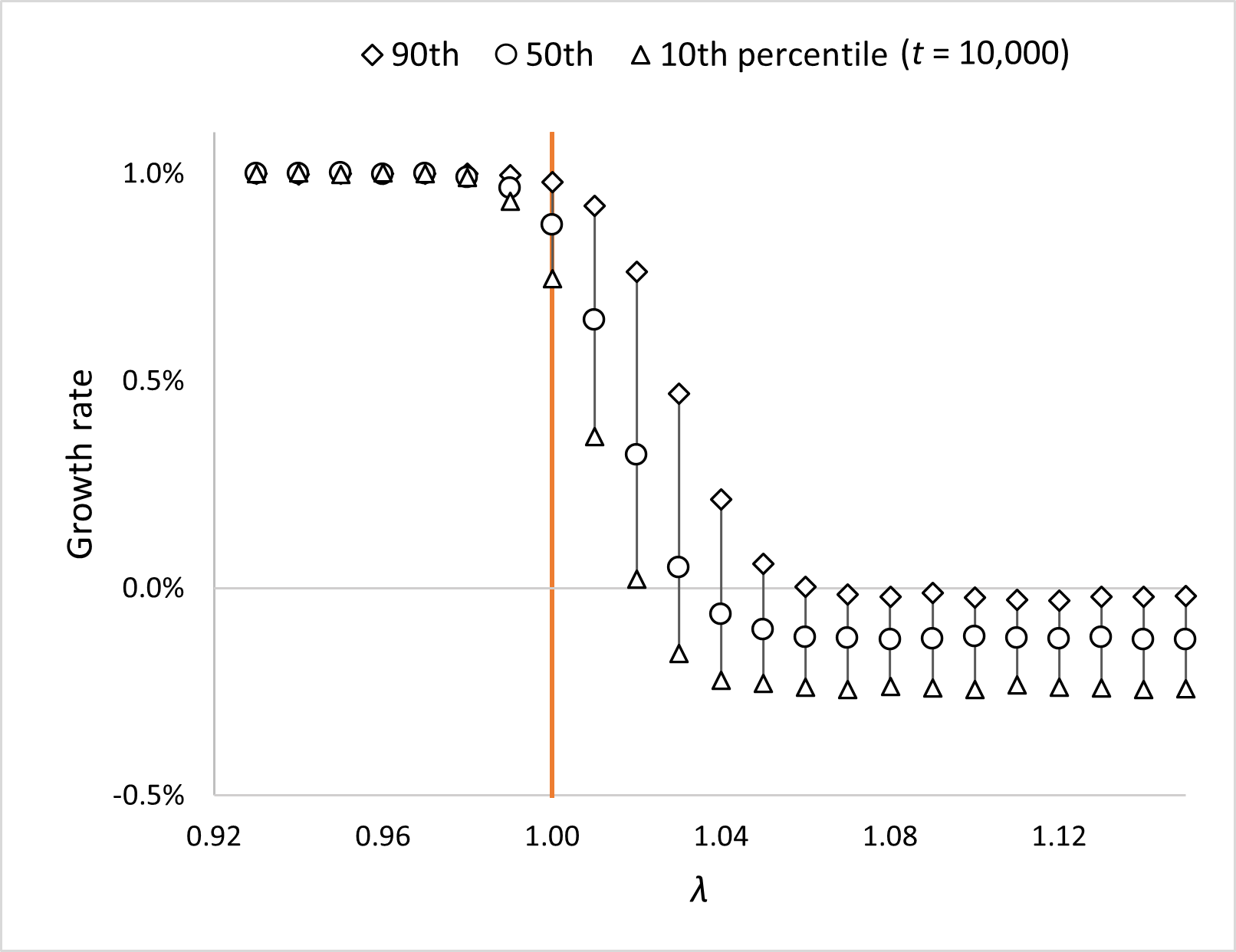}
\caption{
\label{fig:f4}
The qualitative behavior of the GED model is
determined by $\lam$.
If $\lam<1$, all quantiles of the wealth distribution
experience the same growth rate, equal to $\mu$.
The phase transition occurs at $\lam=1$ (orange line),
where different quantiles experience different growth rates
determined by $f$ and $\mu$.
If $\lam>1$, all agents except the richest eventually
experience exponential wealth decay, but short-term
growth is present for many agents.
This short-term growth vanishes more quickly for poorer
quantiles of the wealth distribution, and also more
quickly for higher values of $\lam$.
Snapshots at (a) $t = 5000$ and (b) $t=10,000$.
The values shown are the  exponential growth rates 
of the 10th, 50th, and 90th percentiles
($q=0.1$,$q=0.5$,$q=0.9$),
averaged over 20 runs with
$N = 2500$, $f=0.05$, and $\mu=0.01$. 
For $t \to \infty$, the plot for a specific percentile
converges to a step function in $\lam$.}
\end{figure*}

Research on asset exchange models often focuses on
the states approached as $t \to \infty$ and rarely
examines their behavior on short time scales.
Yet, the presence of variable environmental and
regulatory conditions,
major events that shock economies out of their steady state,
as well as the reality of
finite human lifespans, means that finite-time phenomena are
 at least as relevant for our understanding of real-world systems
as the long-time limits 
of our models. Indeed, any model with parameters kept constant
for an infinite amount of time is sure to offer only a very limited
representation of the behavior of real economies.

As we have shown, in a GED system with $\lambda>1$ 
only one agent enjoys indefinite exponential growth, 
while all other agents eventually suffer exponential decay. 
However, there can be
many agents who experience growth which lasts for a
finite amount of time.
Each agent except the
richest one experiences (with probability $>0.5$) some amount 
of decay due to the yard-sale exchanges at each time step, 
based on their quantile in the 
wealth distribution as specified in Eq.~\ref{eqn:dwqsol}. 
Given values of $\mu$ and $\lambda$,
for some quantiles
this loss can be overcome by the gain the agents enjoy
from the growth and distribution, so that those agents
see some increase at each time step. 
But as shown in Sec.~\ref{sec:lambdagt1},
$\Delta w_i \to 0$ as the time evolves and eventually 
the gains are not enough to wipe out the losses 
from the exchanges. 
Agents in poorer quantiles experience proportionally
more losses from the exchanges, and so the ``turnaround''
from short-term growth into permanent exponential decay 
happens sooner for them, as seen in Fig.~\ref{fig:f3}(a).
We may characterize each quantile by the amount of time during which
growth is experienced, as in Fig.~\ref{fig:f3}(b). 
(These results depend on our choice of initial 
conditions, which is to give all agents the same amount of 
wealth.)
Only the richest agent 
(at the 100th percentile) enjoys permanent growth. 

In Fig.~\ref{fig:f4} we illustrate the effect of $\lambda$ 
on this phenomenon.
As  depicted in Fig.~\ref{fig:f1}, for $\lambda<1$ all ranks 
of the wealth distribution enjoy the same 
rate $\mu$ of exponential growth. 
For $\lambda=1$ the rates of growth diverge,
as described in Sec.~\ref{sec:lambdaeq1}. 
For $\lambda>1$ the single richest
agent eventually captures the entire system growth; however, if
$\lambda$ is close to 1, this capture occurs
more slowly, so that poorer agents may enjoy
some temporary growth for longer durations.
For example, for $\lambda = 1.04$ in Fig.~\ref{fig:f4},
the majority of agents (almost 90\%) are
still experiencing growth at $t=5000$  [Fig.~\ref{fig:f4}(a)], 
but at $t=10,000$ over 50\% of the agents have experienced 
a turnaround and their wealth
is decaying exponentially [Fig.~\ref{fig:f4}(b)].

\section{\label{sec:concl}Discussion and conclusion}

We have used the GED model to illustrate 
wealth inequality dynamics alongside an increase in total wealth
over time.
When a system is growing, it is possible to have
no wealth condensation,
relative wealth condensation, or absolute wealth condensation
as distinct outcomes. In the GED model these outcomes
correspond to $\lambda<1$, $\lambda=1$, 
and $\lambda>1$ respectively.
The mechanisms driving inequality
affect the poorest ranks of the wealth distribution
earlier and more severely than the middle ranks.
Growth can overcome these effects (temporarily
for $\lambda>1$ and permanently for $\lambda=1$) if
the growth rate is large enough, resulting
in positive growth for individual agents even
while inequality is increasing. 
Our work also emphasizes that individual agent experiences 
differ depending on their rank, 
and there
may be a population of agents experiencing indefinite
growth while another population experiences indefinite decay.
Tracing the dynamics by quantile facilitates an
explicit focus on outcomes for the poorest ranks, whose
experience is often erased when system behavior
is studied using metrics that summarize over all agents.


\section*{Acknowledgement}
We thank Fereydoon Family and George Tuthill for useful conversations.



\bibliographystyle{elsarticle-num}
\bibliography{refs2}






\end{document}